# Multimodal Subject Analysis for Archival Graphic Materials

Jinyu Liu, Sharon Perez, Xiaoying Song,
Jason Thomale, Ting Xiao, Lingzi Hong

University of North Texas, USA

## Abstract

Graphic materials in library collections, including photographs, prints, drawings, and posters, remain among the most difficult resources to subject catalog at scale. This paper presents a multimodal framework that combines vision-language models (VLMs) with large language models (LLMs) to generate subject terms for archival graphic materials at the Biblioteca Nacional de España (BNE, National Library of Spain). Using records from the BNE Gráficos collection, we compare three conditions: human catalog assignments, text-only LLM output, and LLM output augmented with VLM-generated image descriptions. The quality of subject terms is evaluated using multiple LLM-based judges. The results show that multimodal input can improve subject term generation in some cases, but performance varies across evaluator models. These findings highlight the potential of AI to enhance subject analysis for graphic materials and the need to interpret LLM-based subject analysis with caution in non-English contexts.

## Introduction

Libraries and archives hold vast collections of graphic materials, including historical photographs, posters, and drawings that document cultural heritage and serve researchers across disciplines. Providing subject access to these visual resources is essential for discovery, yet it remains one of the most labor-intensive tasks in library cataloging. Unlike textual documents, graphic materials offer limited direct sources for deriving metadata: a photograph may carry only a title or a brief archival note, leaving catalogers to interpret visual content manually to assign controlled vocabulary terms. The Biblioteca Nacional de España (BNE, National Library of Spain) holds over 93,000 graphic materials records in its Gráficos (Graphic Materials) collection, many of which lack adequate subject description.

Recent work demonstrates that large language models (LLMs) can generate reasonable subject headings for textual resources when guided by titles and abstracts (Chow et al., 2024; Liu et al., 2025). However, these approaches are fundamentally text dependent. For graphic materials, where visual content is the primary information source, text-only approaches fail to capture the semantic richness of the object itself. A vision-language model (VLM) offers a potential solution by generating natural language descriptions of the image content, thus enabling downstream LLMs to incorporate the otherwise opaque visual information and generate subject terms on both bibliographic metadata and visual evidence. Nevertheless, challenges remain as subject terms must conform not only to the semantic content of the object but also to strict, institution-specific controlled vocabularies. This challenge is further complicated in non-English cataloging contexts, where models must map visual features and generated descriptions to native-language vocabulary systems.

In this study, we investigate how multimodal AI can support subject analysis for Spanish-language archival graphic materials held by the BNE. We use two native controlled vocabularies: the Tesauro de género de forma BNE (TGFBNE, BNE Genre/Form Thesaurus) and the Encabezamientos de Materia de la BNE (EMBNE, BNE Subject Headings). To address the limitations of applying general-purpose models to these strict standards, we introduce a three-phase multimodal framework. We evaluate its effectiveness by comparing three methods for generating subject terms: human-only cataloging, a baseline text-only LLM output, and our proposed framework (LLM output augmented with VLM-generated image descriptions). We further analyze how AI-generated subject terms differ from those assigned by human catalogers.

# Related Work

## Automated Subject Indexing and LLMs

Automated subject indexing has evolved from early rule-based approaches to machine learning to LLM-based generation (Golub, 2021). The problem is typically framed as one of multi-label classification, where each record may be associated with multiple controlled vocabulary terms under highly imbalanced label distributions. Prior work shows that prediction performance is influenced by term frequency, with rare subject terms being harder to predict than common ones (Kazi et al., 2021).

Recent studies have explored using LLMs to generate subject terms in library contexts. Liu et al. (2025) propose a hybrid framework that combines embedding-based models with LLM generation, incorporating label count prediction and vocabulary alignment through structured post-processing. Their results show that constraining LLM outputs improves prediction quality and reduces hallucinated terms. Similarly, Chow et al. (2024) find that GPT-3.5 produces valid Library of Congress Subject Headings (LCSH) for only a small proportion of records in zero-shot settings, which highlights the need for structured approaches.

Benchmark evaluations further illustrate current limitations. The SemEval-2025 LLMs4Subjects task (D’Souza et al., 2025) evaluates automated subject tagging systems and shows that top-performing approaches combine model ensembles with multilingual LLMs. However, these evaluations operate on textual records, leaving subject analysis for visual collections largely unaddressed. Dermentzi et al. (2025) further find that model performance varies across languages, indicating that language and vocabulary structure influence automated subject analysis outcomes.

## Multimodal Models for Visual Collections

Multimodal models provide a foundation for incorporating visual data into subject analysis, with approaches like CLIP (Radford et al., 2021) and subsequent cultural heritage applications demonstrating improvements over text-only baselines (Rei et al., 2023). While recent studies highlight both the challenges of semantic bias (Aske & Giardinetti, 2023) and the potential of LLMs for keyword generation (Li et al., 2025), prior work predominantly evaluates English-language materials and general descriptive keywords. Because general-purpose models struggle with domain-specific standards, developing multimodal workflows that can accurately map visual content to strict, non-English controlled vocabularies remains a critical, underexplored gap in archival cataloging.

# Methodology

## Framework Overview

Directly applying multimodal models to our task fails because they lack the highly specialized knowledge required to navigate the BNE's Spanish controlled vocabularies. Furthermore, text-only LLMs cannot perceive the crucial visual information in archival graphics. Therefore, we propose a multimodal framework for generating Spanish subject terms from archival documents built upon the open-source Qwen model series (Yang et al., 2025). The framework consists of three main phases: (1) Visual content extraction: a VLM translates raw images into natural language representations. (2) Domain-specific instruction fine-tuning: an LLM is trained on textual metadata to better adapt to this domain-specific knowledge. (3) Multimodal integration for subject term generation: the fine-tuned model integrates detailed visual information to predict subject terms for graphic materials.

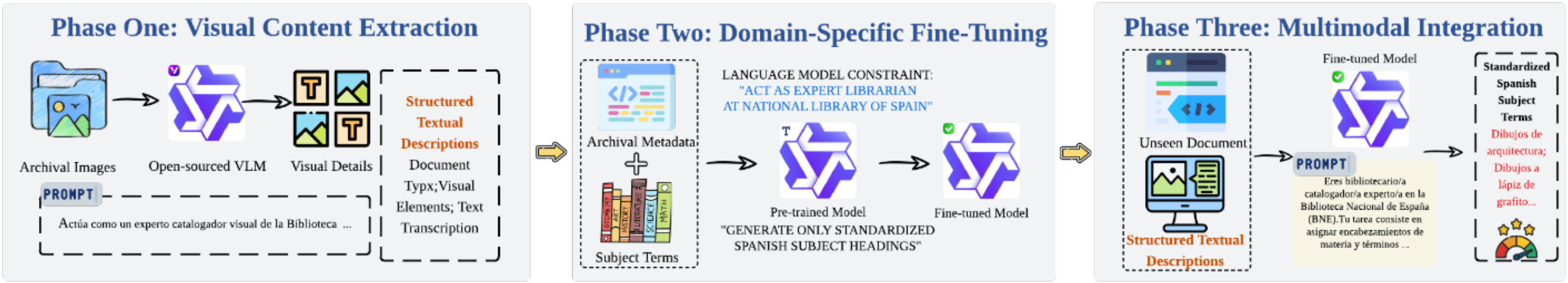

**Figure 1. Overview of the Framework**

### Phase One: Visual Content Extraction

We deploy the open-source Qwen3-VL-30B-A3B-Instruct (Bai et al., 2025) for visual feature extraction. Prompted strictly in Spanish to preserve semantic alignment and prevent hallucination, the VLM acts as an expert visual cataloger. We instruct it to generate a three-part description: (1) document type and technique (i.e., the specific type of graphic material and its medium of creation), (2) visual details of main elements, and (3) literal transcriptions of any embedded texts. This structured output ensures that visual data is readily ingestible for downstream reasoning.

### Phase Two: Domain-Specific Fine-Tuning

Initial zero-shot attempts to predict terms directly from metadata yielded sub-optimal results, as general-purpose models lack exposure to specialized Spanish archival domains. To overcome this, we apply instruction fine-tuning on the Qwen3-30B-A3B-Instruct model (Yang et al., 2025). The model is trained using existing textual metadata (titles and abstracts) and is restructured into strict instruction-response pairs mapped directly to ground-truth subject terms. Instructed via an engineered system prompt to adopt the persona of an expert BNE cataloging librarian, the model is guided by explicit rule-based constraints. These constraints force the network to optimize its prediction strictly for extracting standardized Spanish subject headings, which effectively suppresses its pre-trained tendency to output conversational keywords, unconstrained descriptive language, or hallucinated vocabulary terms.

### Phase Three: Multimodal Integration

During inference for unseen documents, the fine-tuned LLM utilizes a prompt mirroring the strict constraints from Phase Two. The input context is augmented by synthesizing the original textual metadata with the structured VLM-generated visual descriptions from Phase One into a unified context window. Applying its fine-tuned cataloging expertise to this enriched multimodal "vision-text" context allows the model to cross-reference the semantic concepts present in the text with the physical attributes, techniques, and embedded transcriptions identified in the image. This integrated approach allows it to generate precise, standardized Spanish subject terms that represent the archival material.

## Experiment Details

### Data Collection and Pre-processing

The dataset is acquired from the bibliographic records (Bibliográficos) repository of the National Library of Spain (BNE), specifically focusing on graphic materials: drawings, posters, ephemera, engravings, and photographs (dibujos, carteles, efímera, grabados, fotografías). We extract the essential fields (record ID, title, and abstract) from the raw MARC data. After rigorous cleaning to remove missing fields, the dataset is refined to 85,119 textual metadata records, of which 19,505 possess matching digitized images. We use 83,119 of the metadata records to fine tune the text-based model in phase two, saving the remaining 2,000 records to use as the test set for evaluating text-processing capabilities. Ultimately, 324 samples from this test set contain complete multimodal data (titles, abstracts, and images) and are reserved to evaluate the final framework in phase three.

### Implementation Details

For visual extraction in phase one, we deploy Qwen3-VL-30B-A3B-Instruct on an NVIDIA H100 NVL GPU with images normalized to optimal input constraints. For domain-specific fine-tuning in phase two, the Qwen3-30B-A3B-Instruct model is trained on two NVIDIA A40 GPUs (48GB VRAM each). To optimize memory usage, we utilize QLoRA (Dettmers et al., 2023). At the start of phase two, an initial pilot was conducted using a randomly selected 5,000-sample subset of the training data. Following this successful pilot, the model was then scaled and trained on the full dataset for three epochs with a batch size of 8 and a learning rate of 2e-4. During the final multimodal inference on the 324 test samples in phase three, the generation temperature is strictly set to 0.1 to ensure standardized outputs.

## LLM-as-a-Judge Evaluation

Initial zero-shot evaluations using foundational LLMs (e.g., GPT-4o (Achiam et al., 2023), Gemini-1.5-Pro (Team et al., 2024), Llama-3.1-8B (Grattafiori et al., 2024), and Mistral (Jiang et al., 2023)) yielded limited performance, with the best-performing model (GPT-4o) achieving an F1-score of only 0.1426. This poor performance highlighted two issues: first, general-purpose LLMs lack the specialized vocabulary required for Spanish archival cataloging, thus demonstrating the necessity of domain-specific fine-tuning; second, exact-match metrics unfairly penalize semantically valid terms that are absent from the ground truth. To overcome these limitations, we implemented an LLM-as-a-Judge protocol. An ensemble of five state-of-the-art LLMs: GPT-4o, Gemini-1.5-Pro, Claude Opus 4.5 (Anthropic, 2025), Xiaomi MiMo-v2 (Xiao et al., 2026), and Mistral, was instructed to act as expert BNE catalogers. Each judge evaluated the complete document context against three anonymized sets: Candidate A (Human Ground-Truth assigned by expert BNE catalogers), Candidate B (Text-Only output from our fine-tuned LLM), and Candidate C (Multimodal output from our complete framework). The ensemble independently scored each candidate (1–10) based on three metrics: Accuracy, Specificity, and Exhaustivity.

# Experiment Results and Analysis

To comprehensively evaluate the proposed framework, we incorporate automated scoring metrics–precision, recall, and F1-score–with nuanced qualitative evaluations utilizing both an LLM-as-a-judge and human scoring to assess real-world applicability.

## Evaluation of Fine-tuning

To evaluate the impact of fine tuning, we analyze the performance of the model on the 2,000-sample test set. At this stage, the model operates strictly on textual metadata (title and abstract) without visual inputs. To observe the progression of learning, we test different training configurations (Table 1).

**Table 1. Fine-Tuning Progression of Qwen3-30B on Textual Metadata**

| Model | Training Configuration | Precision | Recall | F1 |
| --- | --- | --- | --- | --- |
| | 5,000-Sample Subset | 0.4270 | 0.4016 | 0.3976 |
| Qwen3-30B-A3B-Instruct | Full Dataset - Epoch 1 | 0.6797 | 0.6560 | 0.6534 |
| | **Full Dataset - Epoch 3** | **0.7236** | **0.7028** | **0.7000** |

The results demonstrate that instruction fine-tuning significantly improves performance. While initial training on a 5,000-sample subset yields moderate gains (F1: 0.3976), scaling to the full dataset for three epochs optimizes the model to achieve an F1 score of 0.7000 and precision of 0.7236. This high efficiency is driven by the training data's dense distribution: despite containing over 240,000 term assignments, the dataset maps to a highly concentrated vocabulary of just around 5,000 unique terms. This allows the model to effectively learn the complex mapping between highly variable textual inputs and the standardized target space.

## LLM-as-a-Judge Evaluation Results

The quantitative outcomes of the LLM-as-a-Judge protocol are summarized below. Table 2 details the performance of the three experimental contexts: human cataloging (Candidate A), text-only generation (Candidate B), and our proposed multimodal framework (Candidate C), as evaluated by the 5-model ensemble across three metrics: Accuracy, Specificity, and Exhaustivity.

**Table 2. Average LLM-as-a-Judge Scores (1-10) Across Five Independent Evaluator Models**

| Evaluator Metrics<br>(5-LLM Ensemble Avg.) | Candidate A<br>(Human Ground-Truth) | Candidate B<br>(Text-Only) | Candidate C<br>(Multimodal) |
| --- | --- | --- | --- |
| Accuracy | 7.99 | 6.59 | 7.19 |
| Specificity | 7.43 | 6.61 | 6.92 |
| Exhaustivity | 6.39 | 5.71 | 5.85 |
| **Overall Average** | **7.27** | **6.30** | **6.65** |

As shown in Table 2, the ensemble average scores confirm our framework's practical viability. While the average scores for our proposed framework (Candidate C: 6.65) fall slightly below human experts (Candidate A:7.27), they demonstrate competitive performance. That Candidate C outperforms Candidate B across all metrics validates our core hypothesis: synthesizing VLM-extracted visual features with textual metadata generates more comprehensive and accurate subject terms than text-only inputs.

To complement the automated metrics, a manual review of 20 random records was conducted, which revealed qualitative limitations. First, both models frequently suffered from severe term repetition (e.g., generating Dibujos a pluma (pen drawings) eight times for one record), rendering such outputs unusable. Second, the multimodal model (C) often produced descriptive, generic terms like Barcos (ships) instead of the precise BNE controlled vocabulary term barcos pesqueros (fishing boats). This highlights a misalignment with expert cataloging logic, which demands highly specific terminology. Third, text-only outputs (B) occasionally outperformed multimodal ones; visual input sometimes introduced distracting ambiguity, causing Model C to miss techniques explicitly stated in the abstract. Finally, across all 20 records, neither the human catalogers nor the automated models assigned personal name headings for specific individuals, revealing a systematic gap across all approaches.

# Conclusion

In conclusion, this study introduces an innovative three-phase multimodal framework designed to automate the generation of standardized Spanish subject terms for archival visual materials. Empirical evaluations demonstrate that our framework outperforms zero-shot baselines and achieves semantic accuracy and exhaustivity approaching that of human experts. The framework is built upon open-access public data from the BNE and deployed entirely on local servers. This architectural choice mitigates any risk of sensitive data leakage, ensuring a secure, privacy-preserving automated indexing solution that strictly aligns with the confidentiality requirements. Our primary contribution lies in delivering a practical, open-source tool tailored for the community. This framework provides a robust platform to significantly accelerate the processing, discoverability, and global accessibility of complex historical archives.

# Future Work

Our framework is currently optimized for a specific sub-collection of visual materials. To further extend its applicability, future work will investigate how the framework performs on diverse material types from various international repositories. Additionally, we aim to advance this paradigm by transitioning to an end-to-end multimodal fine-tuning approach for deeper semantic alignment between images and cataloging constraints. Finally, we intend to expand our methodology to encompass multi-lingual subject analysis, investigating cross-lingual knowledge transfer to further scale its practical utility for global digital access.